\documentclass{optica-article}
\journal{opticajournal} 

\articletype{Research Article}

\usepackage{booktabs}
\usepackage{tabularx}
\usepackage{graphicx}

\begin{document}
	
	\title{Quantum Pulse Mode Shifter for Programmable Temporal-Mode Control and High-Dimensional Photonic Entanglement}
	
	\author{Mitra Malekhosseini,and Rahman Nouroozi\authormark{*}}
	
	\address{Department of Physics, Institute for Advanced Studies in Basic Sciences (IASBS), Zanjan, Iran
	}
	
	\email{\authormark{*}rahman.nouroozi@iasbs.ac.ir} 
	
	
	\begin{abstract*} 
		
		\begin{abstract}
			High-dimensional photonic entanglement offers a powerful resource for quantum information processing, yet its practical implementation requires operations that are scalable, programmable, and deterministic. Temporal modes (TMs) provide a particularly attractive encoding platform, combining compatibility with fiber-optic systems with robustness against environmental perturbations. Here, we present the \textbf{Quantum Pulse Mode Shifter (QPMS)}, a programmable architecture that performs deterministic cyclic permutations of photonic temporal modes using cascaded quantum pulse gates. Building on an extension of the path-identity principle to the temporal domain, the QPMS enables the generation of high-dimensional entangled states directly in the temporal-mode basis. A key feature of this approach is that entanglement is heralded solely through photon-pair detection, without the need for projective filtering. Numerical simulations show that, for quantum-pulse-gate efficiencies of 98\% and 95\%, the generated states achieve normalized second-order R\'enyi entropies of 0.92 and 0.86, respectively, for $d=4$, and 0.93 and 0.85 for $d=8$. In all four cases, an entanglement-dimension witness certifies the full dimensionality $d$, although higher-dimensional operation places increasingly stringent demands on gate efficiency. By combining programmable temporal-mode transformations with a filtering-free approach to heralded entanglement generation, the QPMS offers a promising architecture for high-dimensional quantum communication, photonic quantum computing, and quantum networks.
		\end{abstract}
		
	\end{abstract*}
	
	
	\section{Introduction}
	
	Scalable quantum information technologies depend critically on the ability to generate, manipulate, and measure high-dimensional quantum states with high fidelity \cite{Erhard2018,Kues2017}. Encoding quantum information in a large Hilbert space increases the information capacity per photon, makes noise resilience better, and improves the security of quantum communication protocols \cite{Bechmann2000,Cerf2002,Erhard2020}. For this reason, finding practical photonic platforms that allow deterministic control of high-dimensional quantum states has become a central goal in quantum information science.
	
	Polarization-entangled Bell states can be generated routinely with spontaneous parametric down-conversion and manipulated with standard linear optical elements, and this has made polarization the dominant degree of freedom in photonic quantum information processing \cite{Kwiat1995}. Polarization is, however, limited to a two-dimensional Hilbert space, which restricts its use in protocols that benefit from higher-dimensional encoding, for instance high-capacity quantum communication and high-dimensional quantum key distribution (QKD) \cite{Bechmann2000,Cerf2002}.
	
	To go beyond this limit, several other photonic degrees of freedom have been explored. Among them, the orbital angular momentum (OAM) of light gives access to a Hilbert space that is in principle unbounded, and it has enabled a number of demonstrations of high-dimensional quantum communication with improved information capacity and security \cite{Mair2001,Leach2010,Dada2011,Groblacher2006,Barreiro2008,Leach2012}. OAM states can be generated and manipulated efficiently with linear optical elements \cite{Berkhout2010}. Their practical deployment is nevertheless still difficult, since they are incompatible with standard single-mode fiber networks, sensitive to environmental perturbations such as atmospheric turbulence, and hard to keep modally pure over long-distance transmission \cite{Ndagano2017}.
	
	An attractive alternative exploits the time-frequency degree of freedom through temporal modes (TMs), a complete set of mutually orthogonal broadband wave-packet states \cite{Titulaer1966,Brecht2015}. Unlike spatial modes, temporal modes overlap in both time and frequency, yet remain field-orthogonal. Because all temporal modes share the same spatial profile, they are naturally compatible with single-mode fibers and integrated photonic platforms. Their overlapping spectra also make them quite robust against stationary or slowly varying perturbations such as linear dispersion, which is why they are well suited for practical quantum communication networks and distributed quantum information processing \cite{Brecht2015,Allgaier2017}. The temporal-mode formalism applies to a wide range of quantum optical states, including squeezed and continuous-variable states \cite{Roslund2013,Averchenko2014}, and, notably, the \emph{single-photon} regime, in which temporal modes form a complete orthonormal basis for demonstrating various quantum photonic information protocols.
	
	Access to individual temporal modes is provided by the quantum pulse gate (QPG), which uses dispersion-engineered nonlinear frequency conversion to achieve mode-selective interactions \cite{Eckstein2011,Brecht2014}. Mode-selective conversion, sorting, and tomography of temporal modes with QPGs have already been demonstrated experimentally and studied theoretically \cite{Brecht2014,Reddy2014,Ansari2018PRL,Ansari2018Optica,Reddy2018,Serino2023}. A QPG also acts as a beam-splitter-like unitary between one temporal mode and a mode of an auxiliary frequency band, and a sequence of QPGs can in principle implement single-qudit gates \cite{Brecht2015}. Programmable unitary operations have been developed as well in the closely related frequency-bin encoding \cite{Kues2017,Lukens2017,Lu2018}.
	What is still missing is an explicit and resource-efficient construction of a temporal-mode permutation that can be embedded in a multi-source entanglement generator, together with an analysis of how it performs at finite conversion efficiency.
	
	In this work we introduce the \emph{Quantum Pulse Mode Shifter} (QPMS), a programmable device that performs deterministic and coherent transformations between temporal modes. By interconnecting QPGs, the QPMS realizes cyclic permutations of temporal-mode basis states and thereby implements generalized high-dimensional Pauli shift operators. QPGs are normally operated as mode-selective filters or detectors, but here they are used as coherent building blocks of a unitary operation inside the temporal-mode Hilbert space, giving a key element for the programmable manipulation of temporal-mode qudits.
	
	As one application of this capability, we extend the path-identity principle --- which was proposed for photon paths and other degrees of freedom \cite{Krenn2017,Hochrainer2022} and demonstrated experimentally for orbital angular momentum \cite{Kysela2020}--- to the temporal-mode domain. Combining programmable temporal-mode transformations with path identity gives a modular approach for generating high-dimensional temporal-mode entanglement. Our numerical simulations indicate that the proposed architecture generates heralded entangled states up to dimension $d=8$, and beyond, with entropy and dimension witness staying close to their ideal values for QPG conversion efficiencies $\eta\gtrsim0.95$. The efficiency required to certify the full dimension, however, grows with $d$. These results identify the QPMS as a building block for high-dimensional quantum information processing based on temporal modes.

	\section{Temporal Mode Basis and Single-Photon States}
	
	Temporal modes (TMs) form a complete orthonormal basis of broadband wave-packet states in the time-frequency degree of freedom \cite{Titulaer1966,Brecht2015}. For a fixed spatial mode and polarization, any single-photon quantum state can be written as
	
	\begin{equation}
	|\psi\rangle=\sum_j c_j |A_j\rangle,
	\end{equation}
	
	where the complex coefficients obey $\sum_j |c_j|^2=1$. The basis state of the $j$th temporal mode is
	
	\begin{equation}
	|A_j\rangle=
	\int\frac{d\omega}{2\pi}
	f_j(\omega)
	\hat a^\dagger(\omega)|0\rangle,
	\end{equation}
	
	where $f_j(\omega)$ is the normalized spectral amplitude of the mode and $\hat a^\dagger(\omega)$ creates a photon of angular frequency $\omega$. The temporal-mode functions satisfy the orthonormality relation
	
	\begin{equation}
	\frac{1}{2\pi}
	\int d\omega\,
	f_j^*(\omega)f_k(\omega)
	=\delta_{jk},
	\end{equation}
	
	ensuring that the states obey
	
	\begin{equation}
	\langle A_j|A_k\rangle=\delta_{jk}.
	\end{equation}
	
	Because the set $\{f_j(\omega)\}$ is complete, any single-photon spectral wavefunction has a unique decomposition in this basis. Unlike spatial modes, temporal modes occupy the same spatial profile and stay orthogonal only through their spectral-temporal structure, which makes them naturally compatible with single-mode fiber systems.
	
	\subsection{Quantum Pulse Gates}
	
	Mode-selective access to temporal modes is provided by the quantum pulse gate (QPG), which uses dispersion-engineered nonlinear frequency conversion in $\chi^{(2)}$ waveguides \cite{Eckstein2011,Brecht2014}. In the undepleted-pump approximation, the interaction Hamiltonian is
	
	\begin{equation}
	\hat H_{\mathrm{int}}
	=
	\hbar\theta
	\int d\omega_i d\omega_o\,
	F(\omega_i,\omega_o)
	\hat c^\dagger(\omega_o)
	\hat a(\omega_i)
	+\mathrm{H.c.},
	\end{equation}
	
	where $\theta$ is the effective interaction strength, $\hat a(\omega_i)$ annihilates an input photon, $\hat c^\dagger(\omega_o)$ creates the upconverted photon, and $F(\omega_i,\omega_o)$ is the transfer function set by the pump spectrum and the phase-matching function of the nonlinear medium.
	
	By engineering the group-velocity matching and the pump-pulse shape, the transfer function can be made to select one input temporal mode, which is then converted into a single output mode of the auxiliary frequency band with conversion efficiency $\eta=\sin^2\theta$. All orthogonal input modes are essentially transmitted unchanged \cite{Brecht2015,Reddy2018}. In the single-photon subspace spanned by the addressed input mode $|A_j\rangle$ and the output mode $|C\rangle$, the QPG therefore acts as the beam-splitter-like unitary
	
	\begin{equation}
	\hat U_j(\theta)
	=
	\hat I-|A_j\rangle\langle A_j|-|C\rangle\langle C|
	+\cos\theta\left(|A_j\rangle\langle A_j|+|C\rangle\langle C|\right)
	+\sin\theta\left(|C\rangle\langle A_j|-|A_j\rangle\langle C|\right),
	\label{eq:qpg_unitary}
	\end{equation}
	
	where $\hat U_j\equiv\hat U_j(\pi/2)$ denotes full conversion, $\eta=1$ \cite{Brecht2015}. The QPG can also be run in reverse, converting $|C\rangle$ back into the addressed mode. A single-stage QPG has limited selectivity because of time-ordering effects, and near-unit selectivity needs a two-stage, Ramsey-type configuration \cite{Reddy2014,Reddy2018,Brecht2015}. Throughout this work we assume ideal mode selectivity, so the only imperfection of a QPG is a finite conversion efficiency. In this idealized picture, the QPG works as a mode-selective frequency converter that can be used for projective measurements and temporal-mode filtering.
	
	A single QPG converts one temporal mode into a mode of a different frequency band, so by itself it does not perform a permutation within the temporal-mode Hilbert space of a fixed band. Combining several QPGs, and using the auxiliary band as an intermediate processing space, allows coherent transformations within that space \cite{Brecht2015}. The QPMS introduced below is one specific, resource-optimized construction of this kind, tailored to the generation of high-dimensional entanglement.
	
	\subsection{Path Identity and High-Dimensional Entanglement}
	
	The path-identity principle exploits quantum indistinguishability to generate entanglement without any direct interaction between photons that originate from different sources \cite{Krenn2017,Hochrainer2022}. Its roots go back to induced coherence \cite{Zou1991}. Consider $d$ identical spontaneous parametric down-conversion (SPDC) sources, operated in the low-gain regime where higher-order pair generation is negligible and coherently pumped by a common laser pulse. If the photon pairs from all sources are emitted into the same spatial channel, the probability amplitudes of the different pair-generation events add coherently. The information about which source produced a detected pair is then carried only by the degree of freedom that is deliberately made different for each source, which in the present work is the temporal-mode index.
	
	Assuming equal generation amplitudes, the resulting biphoton state is
	
	\begin{equation}
	|\psi_d\rangle
	=
	\frac{1}{\sqrt d}
	\sum_{j=0}^{d-1}
	e^{i\phi_j}
	|j\rangle_s|j\rangle_i,
	\end{equation}
	
	where $|j\rangle_s$ and $|j\rangle_i$ denote the $j$th temporal mode of the signal and idler photons, respectively, and $\phi_j$ are phases that can be controlled experimentally. For equal amplitudes and suitably chosen phases, this state is a maximally entangled qudit state of dimension $d$. In this work we use the proposed Quantum Pulse Mode Shifter (QPMS) to extend the path-identity approach from spatial and orbital-angular-momentum encoding to the temporal-mode basis.
	
	\section{Quantum Pulse Mode Shifter}
	
	\subsection{Principle of Operation}
	
	The Quantum Pulse Mode Shifter (QPMS) is a unitary device built for the coherent manipulation of photonic temporal modes. A conventional quantum pulse gate (QPG) performs mode-selective frequency conversion for filtering or projective measurements. The QPMS, in contrast, realizes deterministic unitary transformations on the temporal-mode Hilbert space of a fixed frequency band, and the auxiliary band of the QPGs is used only as an intermediate processing space (Sec.~3.4). Its main function is to map one temporal mode onto another while keeping the quantum coherence of arbitrary superposition states unchanged.
	
	Let
	\[
	\mathcal{H}_d=\mathrm{span}\{|A_0\rangle,|A_1\rangle,\ldots,|A_{d-1}\rangle\}
	\]
	denote a $d$-dimensional temporal-mode Hilbert space with orthonormal basis
	$\{|A_j\rangle\}$. The fundamental operation of the QPMS is the cyclic permutation
	
	\begin{equation}
	|A_j\rangle
	\longrightarrow
	|A_{(j+1)\bmod d}\rangle,
	\qquad
	j=0,1,\ldots,d-1,
	\label{eq:cyclic_shift}
	\end{equation}
	
	where the modulo operation imposes the periodic boundary condition
	
	\begin{equation}
	|A_d\rangle \equiv |A_0\rangle.
	\end{equation}
	
	Since the transformation is unitary, the orthonormality of the temporal-mode basis is preserved,
	
	\begin{equation}
	\langle A_i|A_j\rangle=\delta_{ij},
	\end{equation}
	
	and any arbitrary single-photon temporal-mode state,
	
	\begin{equation}
	|\psi\rangle
	=
	\sum_{j=0}^{d-1}
	c_j|A_j\rangle,
	\qquad
	\sum_{j=0}^{d-1}|c_j|^2=1,
	\end{equation}
	
	transforms according to
	
	\begin{equation}
	|\psi\rangle
	\longrightarrow
	\sum_{j=0}^{d-1}
	c_j
	|A_{(j+1)\bmod d}\rangle.
	\label{eq:state_shift}
	\end{equation}
	
	Equation~(\ref{eq:state_shift}) shows that the QPMS relabels the temporal-mode basis deterministically, while all probability amplitudes and relative phases stay unchanged. In the ideal lossless case, this means that arbitrary temporal-mode qudit states can be manipulated coherently, with no need for measurement or post-selection.
	
	This cyclic permutation is the fundamental operation of the proposed device. In the following subsection we show that it is generated by the generalized Pauli shift operator, and we then show how it can be realized with cascaded quantum pulse gates.
	
	\subsection{Generalized Pauli Shift Operator}
	
	The cyclic transformation introduced above is generated by the generalized Pauli shift operator, which acts on the $d$-dimensional temporal-mode Hilbert space. In the orthonormal basis
	$\{|A_0\rangle,|A_1\rangle,\ldots,|A_{d-1}\rangle\}$,
	it is defined as
	
	\begin{equation}
	\hat{X}_d
	=
	\sum_{j=0}^{d-1}
	|A_{(j+1)\bmod d}\rangle
	\langle A_j|,
	\label{eq:Xd_definition}
	\end{equation}
	
	whose action on the basis states is
	
	\begin{equation}
	\hat{X}_d|A_j\rangle
	=
	|A_{(j+1)\bmod d}\rangle.
	\label{eq:Xd_action}
	\end{equation}
	
	In matrix form,
	
	\begin{equation}
	\hat{X}_d=
	\begin{pmatrix}
	0&0&0&\cdots&0&1\\
	1&0&0&\cdots&0&0\\
	0&1&0&\cdots&0&0\\
	\vdots&\vdots&\vdots&\ddots&\vdots&\vdots\\
	0&0&0&\cdots&1&0
	\end{pmatrix},
	\label{eq:Xd_matrix}
	\end{equation}
	
	which is a permutation matrix, so
	
	\begin{equation}
	\hat{X}_d^\dagger=\hat{X}_d^{-1},
	\end{equation}
	
	and therefore
	
	\begin{equation}
	\hat{X}_d^\dagger\hat{X}_d=\hat{I},
	\end{equation}
	
	confirming that $\hat{X}_d$ is unitary.
	
	Repeated application of the operator generates the cyclic group
	
	\begin{equation}
	\hat{X}_d^{\,d}=\hat{I},
	\end{equation}
	
	indicating that the initial temporal-mode configuration is recovered after $d$ successive applications.
	
	Together with the generalized phase operator
	
	\begin{equation}
	\hat{Z}_d
	=
	\sum_{j=0}^{d-1}
	\omega^j
	|A_j\rangle
	\langle A_j|,
	\qquad
	\omega=e^{2\pi i/d},
	\end{equation}
	
	the shift operator obeys the generalized Weyl--Heisenberg commutation relation
	
	\begin{equation}
	\hat{Z}_d\hat{X}_d
	=
	\omega
	\hat{X}_d\hat{Z}_d,
	\end{equation}
	
	which is the generalized Pauli (Weyl--Heisenberg) algebra \cite{Schwinger1960,Gottesman1999} that underlies high-dimensional qudit quantum information processing. The shift gate $\hat{X}_d$ has already been realized experimentally for the orbital angular momentum of single photons with $d=4$ \cite{Babazadeh2017}. The QPMS gives its counterpart for temporal modes.
	
	The operator $\hat{X}_d$ therefore gives the mathematical description of the QPMS, and the cyclic temporal-mode transformation of Eq.~(\ref{eq:cyclic_shift}) corresponds directly to its action on the computational basis. In the next subsection we show how this global unitary can be decomposed into elementary mode-exchange operations that are realizable experimentally.
	
	\subsection{Construction from Elementary Mode-Exchange Operators}
	
	The generalized Pauli shift operator gives a compact mathematical description of the QPMS, but implementing it directly as a high-dimensional unitary transformation is experimentally difficult. A more practical route is to decompose the global operation into a sequence of elementary two-mode transformations, each of which acts on a two-dimensional subspace of the temporal-mode Hilbert space.
	
	For this purpose we introduce the elementary mode-exchange operator $\hat{Q}_{ij}$, which exchanges the temporal modes $\{|A_i\rangle,|A_j\rangle\}$ and leaves all other basis states unchanged. Its action is
	
	\begin{align}
	\hat{Q}_{ij}|A_i\rangle &= |A_j\rangle,\\
	\hat{Q}_{ij}|A_j\rangle &= |A_i\rangle,\\
	\hat{Q}_{ij}|A_k\rangle &= |A_k\rangle,
	\qquad k\neq i,j.
	\end{align}
	
	The corresponding operator is
	
	\begin{equation}
	\hat{Q}_{ij}
	=
	\hat{I}
	-
	|A_i\rangle\langle A_i|
	-
	|A_j\rangle\langle A_j|
	+
	|A_i\rangle\langle A_j|
	+
	|A_j\rangle\langle A_i|,
	\label{eq:swap_operator}
	\end{equation}
	
	where $\hat{I}$ is the identity operator on $\mathcal{H}_d$.
	
	Since $\hat{Q}_{ij}$ is both Hermitian and unitary,
	
	\begin{equation}
	\hat{Q}_{ij}^{\dagger}
	=
	\hat{Q}_{ij},
	\qquad
	\hat{Q}_{ij}^{2}
	=
	\hat{I},
	\end{equation}
	
	it exchanges the selected temporal modes coherently, while normalization and relative phases are preserved.
	
	The generalized Pauli shift operator of Eq. (\ref{eq:Xd_definition}) can be synthesized from a sequence of adjacent mode exchanges,
	
	\begin{equation}
	\hat{X}_d
	=
	\hat{Q}_{0,1}
	\hat{Q}_{1,2}
	\cdots
	\hat{Q}_{d-3,d-2}
	\hat{Q}_{d-2,d-1},
	\label{eq:Xd_decomposition}
	\end{equation}
	
	with the operators applied from right to left, so $\hat{Q}_{d-2,d-1}$ is the one that acts first.
	
	To check this decomposition, note that a mode $|A_j\rangle$ with $j\le d-2$ is left untouched by the factors $\hat{Q}_{d-2,d-1},\ldots,\hat{Q}_{j+1,j+2}$, is then mapped to $|A_{j+1}\rangle$ by $\hat{Q}_{j,j+1}$, and is untouched again by the remaining factors $\hat{Q}_{j-1,j},\ldots,\hat{Q}_{0,1}$, since none of these involve $|A_{j+1}\rangle$. The last mode $|A_{d-1}\rangle$ behaves differently: it is carried through every exchange, $|A_{d-1}\rangle\to|A_{d-2}\rangle\to\cdots\to|A_0\rangle$. The full sequence therefore realizes the cyclic permutation
	
	\begin{equation}
	|A_j\rangle
	\longrightarrow
	|A_{(j+1)\bmod d}\rangle,
	\end{equation}
	
	which reproduces the action of $\hat{X}_d$ defined in Eq.~(\ref{eq:Xd_definition}).
	
	Equation~(\ref{eq:Xd_decomposition}) is the key link between the abstract shift operator and its physical implementation. Rather than realizing one single high-dimensional unitary, the QPMS is built from a sequence of two-mode exchanges that are accessible experimentally. The decomposition needs $d-1$ exchanges and is the basis for the cascaded-QPG implementation described in the following subsection.
	
	\subsection{Physical Realization Using Cascaded Quantum Pulse Gates}
	
	The decomposition derived in the previous subsection gives a direct route to the experimental realization of the Quantum Pulse Mode Shifter. Because each elementary mode-exchange operator acts only on a two-dimensional subspace of the temporal-mode Hilbert space, the full transformation can be built from a sequence of mode-selective interactions. Quantum pulse gates (QPGs), which allow selective frequency conversion between individual temporal modes, are a natural platform for realizing these elementary operations.
	
\begin{figure}[htbp]
		\centering
		\includegraphics[width=\linewidth]{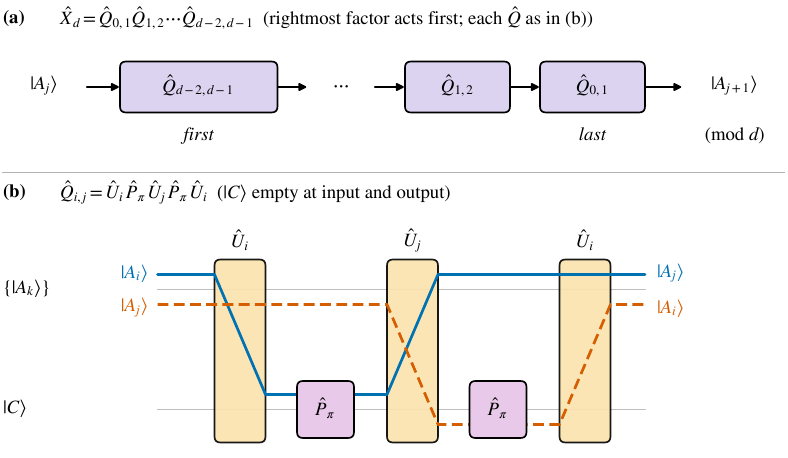}
		\caption{Decomposition of the QPMS into quantum pulse gates. (a) The cyclic shift $\hat{X}_d$ is the product of $d-1$ two-mode exchanges, $\hat{X}_d=\hat{Q}_{0,1}\hat{Q}_{1,2}\cdots\hat{Q}_{d-2,d-1}$, the rightmost factor acting first [Eq.~(\ref{eq:Xd_decomposition})]. (b) One exchange $\hat{Q}_{i,j}$ consists of three QPGs $\hat U$, operated at unit conversion efficiency, with pump pulses shaped to address $|A_i\rangle$, $|A_j\rangle$, and $|A_i\rangle$, and of two $\pi$ phase shifts $\hat P_\pi$ of the auxiliary mode $|C\rangle$ [Eq.~(\ref{eq:exchange_qpg})]. Each QPG (vertical bar) transfers the addressed mode between the band of the modes $|A_k\rangle$ and the auxiliary band. The solid and dashed lines trace a photon initially in $|A_i\rangle$ and in $|A_j\rangle$, respectively; the two photons exchange their modes, all other modes are transmitted unchanged, and $|C\rangle$ is empty at the input and at the output.}
		\label{fig:qpms_design}
	\end{figure}

	Each mode-exchange operator is implemented with three QPGs, which use the auxiliary mode $|C\rangle$ as a temporary buffer (Fig.~\ref{fig:qpms_design}). Let $\hat U_j$ denote the QPG of Eq.~(\ref{eq:qpg_unitary}) operated at full conversion, $\eta=1$, with a pump pulse shaped to address $|A_j\rangle$, and let $\hat P_\pi$ be a $\pi$ phase shift applied to the auxiliary mode. The exchange is then
	
	\begin{equation}
	\hat{Q}_{ij}
	=
	\hat U_i\,\hat P_\pi\,\hat U_j\,\hat P_\pi\,\hat U_i,
	\label{eq:exchange_qpg}
	\end{equation}
	
	and acts on states in which $|C\rangle$ is initially empty. A photon in $|A_i\rangle$ is converted to $|C\rangle$ by the first gate and then reconverted into $|A_j\rangle$ by $\hat U_j$. A photon in $|A_j\rangle$ is not affected by the first gate, is converted to $|C\rangle$ by $\hat U_j$, and is reconverted into $|A_i\rangle$ by the last gate. All other modes pass through unchanged, and $|C\rangle$ is again empty at the output. The two phase shifts compensate the sign picked up in the conversion, since $\hat U_j|C\rangle=-|A_j\rangle$ at $\eta=1$. Without them, the exchanged modes would acquire a factor $-1$ relative to all other modes. The pump-pulse shape of each QPG is set independently to address the required mode, which keeps the mode selectivity high throughout the cascade.
	
	The action of an elementary mode-exchange operator on an arbitrary input state,
	
	\begin{equation}
	|\psi\rangle
	=
	\sum_{k=0}^{d-1}
	c_k|A_k\rangle,
	\end{equation}
	
	is
	
	\begin{equation}
	|\psi'\rangle
	=
	\sum_{k\neq i,j}
	c_k|A_k\rangle
	+
	c_i|A_j\rangle
	+
	c_j|A_i\rangle,
	\end{equation}
	
	which shows that only the amplitudes of the selected temporal modes are exchanged, while all other components are left untouched. Because every elementary operation is unitary, arbitrary superposition states stay coherent through the whole cascade.
	
	By carrying out the sequence of mode-exchange operators specified in Eq.~(\ref{eq:Xd_decomposition}), the cascaded QPG architecture realizes the generalized Pauli shift operator $\hat{X}_d$, and with it the cyclic temporal-mode transformation of Eq.~(\ref{eq:cyclic_shift}). Each exchange uses three QPGs, so the shift $\hat{X}_d$ needs $3(d-1)$ QPG operations in total.
	
	A key feature of this architecture is its modularity. Every QPG stage performs the same elementary operation, and the overall transformation is set entirely by the programmed sequence of addressed temporal modes together with the corresponding pump-pulse profiles. The same hardware can therefore implement different unitary transformations through software-controlled reconfiguration, without any change to the underlying nonlinear optical platform. This makes the architecture a modular framework for programmable temporal-mode quantum photonic circuits.
	
	Figure~\ref{fig:qpms_design} illustrates this decomposition of the QPMS into elementary mode exchanges and how they are realized with cascaded, mode-selective QPG stages.
	
	\subsection{Resource-Optimized Implementation}
	
	The cascaded implementation described above gives a straightforward realization of the Quantum Pulse Mode Shifter, but applying the full shift $\hat X_d$ between every pair of successive SPDC sources (Sec.~3.6) requires $(d-1)^2$ elementary exchanges per photon arm. The number of sequential mode-selective interactions therefore grows quadratically with the Hilbert-space dimension. As $d$ increases, the accumulated effects of finite conversion efficiency, optical loss, and phase errors degrade the fidelity of the implemented transformation, so an optimized implementation that needs fewer exchanges is desirable.
	
	To this end, we introduce a family of cumulative shift operators,
	$\hat{G}_i^{(d)}$, defined by
	
	\begin{equation}
	\hat{G}_i^{(d)}
	=
	\hat{Q}_{0,1}
	\hat{Q}_{1,2}
	\cdots
	\hat{Q}_{i-1,i},
	\qquad
	i=1,2,\ldots,d-1,
	\label{eq:G_definition}
	\end{equation}
	
	where each operator is the cumulative action of adjacent mode-exchange operations on the first $(i+1)$ temporal modes.
	
	Unlike the elementary operators $\hat{Q}_{ij}$, which exchange only two temporal modes, $\hat{G}_i^{(d)}$ is the cyclic shift of the first $(i+1)$ temporal modes: $\hat{G}_i^{(d)}|A_j\rangle=|A_{j+1}\rangle$ for $j<i$, $\hat{G}_i^{(d)}|A_i\rangle=|A_0\rangle$, and the remaining basis states are left unchanged. These cumulative operators give a compact description of the overall transformation and are convenient building blocks for implementing the QPMS.
	
	The generalized Pauli shift operator is then simply expressed as
	
	\begin{equation}
	\hat{X}_d
	=
	\hat{G}_{d-1}^{(d)},
	\label{eq:G_final}
	\end{equation}
	
	or, when intermediate transformations are needed, as a sequence of cumulative shift operations.
	
	The advantage of this formulation comes from the structure of the source chain. When the $i$th QPMS stage acts, only the modes $|A_0\rangle,\ldots,|A_{i-1}\rangle$ are populated (Sec.~3.6), so the wrap-around term of the cyclic shift is never needed and the stage requires only $i$ exchanges instead of $d-1$. The total number of exchanges per photon arm then becomes $\sum_{i=1}^{d-1}i=d(d-1)/2$ instead of $(d-1)^2$, and the transformation stays unitary.
	
	For $d=4$, the optimized implementation needs six exchanges instead of nine, and for $d=8$ it needs 28 instead of 49. With three QPGs per exchange, this comes to 18 and 84 QPGs per photon arm, respectively. The resource count still grows quadratically with $d$, but with roughly half the prefactor of the direct implementation. Since every nonlinear interaction adds insertion loss and phase uncertainty, this reduction should improve both the overall efficiency and the operational fidelity of the QPMS.
	
	\begin{figure}[htbp]
		\centering
		\includegraphics[width=\linewidth]{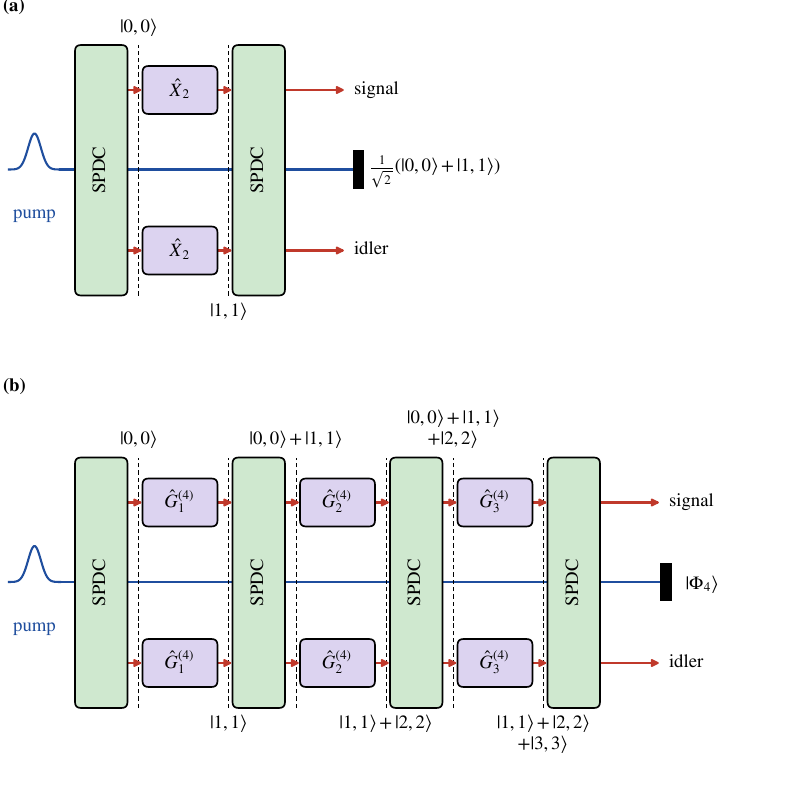}
		\caption{Generation of time-entangled photon pairs by path identity with QPMS stages. A common pump pulse (blue line, blocked after the last source) coherently drives the SPDC sources, each of which emits a pair in $|A_0\rangle_s|A_0\rangle_i$. Between successive sources, QPMS stages act on the signal and the idler photon and raise the temporal-mode index of every pair generated upstream by one. Dashed lines mark the two-photon state after each source (above) and after each QPMS stage (below), with $|j,j\rangle\equiv|A_j,A_j\rangle$. (a) Minimal case $d=2$ with the shift $\hat X_2$; the output is $(|A_0,A_0\rangle+|A_1,A_1\rangle)/\sqrt{2}$. (b) Resource-optimized scheme for $d=4$ with the cumulative shift operators $\hat G_i^{(4)}$ ($i=1,2,3$); the output is $|\Phi_4\rangle=\frac{1}{2}\sum_{j=0}^{3}|A_j,A_j\rangle$. Pump delay lines, phase stabilization, and the shaped pump pulses of the QPGs inside each QPMS stage are not drawn.}
		\label{fig:Iqpms_setup}
	\end{figure}
	
	Figure~\ref{fig:Iqpms_setup} illustrates the optimized architecture for generating temporal-mode entanglement of dimension $d=2$ and $d=4$. The cumulative shift operators sit between successive SPDC sources and progressively transform the generated temporal modes, while coherence among all generation pathways is preserved.
	
	\subsection{Generation of High-Dimensional Temporal-Mode Entanglement via Path Identity}
	
	The Quantum Pulse Mode Shifter makes it possible to extend the path-identity principle from spatial degrees of freedom to the temporal-mode domain. In conventional path-identity schemes, entanglement comes from the coherent superposition of indistinguishable photon-pair generation events produced by several nonlinear sources \cite{Krenn2017,Hochrainer2022}. Here, deterministic temporal-mode transformations implemented by the QPMS take the place of spatial-mode operations. This gives a route to high-dimensional temporal-mode entanglement, although the required resources grow with the dimension (Sec.~3.5).
	
	Consider $d$ identical SPDC sources, operated in the low-gain regime and coherently pumped by a common laser pulse. Each source is assumed to be dispersion-engineered so that it generates photon pairs in a single pair of temporal modes \cite{Mosley2008,EcksteinPRL2011,Brecht2015}, taken here to be the fundamental one,
	
	\begin{equation}
	|A_0\rangle_s|A_0\rangle_i,
	\end{equation}
	
	with the subscripts $s$ and $i$ labeling the signal and idler photons, respectively.
	
	Between successive SPDC sources, a QPMS stage acts on both the signal and the idler photon. Each photon arm has its own QPMS, designed for its own frequency band, and applies the generalized Pauli shift operator (or the cumulative operator $\hat{G}_i^{(d)}$ of Sec.~3.5, which has the same action on the populated modes),
	
	\begin{equation}
	\hat{X}_d|A_j\rangle
	=
	|A_{(j+1)\bmod d}\rangle,
	\end{equation}
	
	which raises the temporal-mode index of photon pairs generated by the preceding sources, while newly generated pairs are left unchanged. After the last stage, the photon pairs from the different SPDC sources occupy distinct temporal modes,
	
	\begin{equation}
	|A_0,A_0\rangle,
	|A_1,A_1\rangle,
	\ldots,
	|A_{d-1},A_{d-1}\rangle.
	\end{equation}
	
	All photons propagate in the same spatial channel, so the spatial path carries no information about the origin of a photon pair. That information is contained only in the temporal-mode index assigned by the QPMS stages. Conditioned on the detection of one photon pair, the resulting two-photon state is the coherent superposition
	
	\begin{equation}
	|\Psi_d\rangle
	=
	\frac{1}{\sqrt d}
	\sum_{j=0}^{d-1}
	e^{i\phi_j}
	|A_j\rangle_s
	|A_j\rangle_i,
	\label{eq:TM_entangled}
	\end{equation}
	
	where $\phi_j$ is the relative phase of the $j$th generation pathway. These phases come from optical path lengths, pump phases, and frequency-conversion processes. They can be controlled through phase stabilization, which needs to cover both the pump phases at the different sources and the phases picked up in the QPMS stages.
	
	When all generation amplitudes are equal and the relative phases are set appropriately, Eq.~(\ref{eq:TM_entangled}) describes a maximally entangled qudit state of dimension $d$. The dimensionality is thus set only by the number of coherently pumped SPDC sources and the corresponding sequence of temporal-mode shift operations. At finite conversion efficiency the amplitudes become unequal, because pairs from different sources go through different numbers of exchanges. This effect is quantified in Sec.~4.
	
	One notable advantage of this architecture is that it separates photon-pair generation from temporal-mode encoding. Conventional approaches rely on engineering the joint spectral amplitude during SPDC, whereas the present scheme first generates photon pairs in a single, well-defined temporal mode and only then transforms them through deterministic unitary operations implemented by the QPMS. This modular strategy allows the photon-pair source and the temporal-mode transformation to be optimized independently. The price to pay is that the number of sources and QPG stages grows with the dimension. Shaping the pump to engineer the joint spectral amplitude of a single source also generates temporal-mode entangled states of controllable dimension, without any additional stages \cite{Brecht2015,Ansari2018Optica}. In that case, however, the Schmidt weights are fixed by the pump shape and the phase-matching function, and they become unbalanced as the dimension grows \cite{Brecht2015}. In the present scheme, the weights and the phases $\phi_j$ of Eq.~(\ref{eq:TM_entangled}) are instead set by the pump amplitude and phase at each source. This allows maximally entangled states as well as arbitrarily weighted ones, and the QPMS itself is a general temporal-mode shift that can act on photons from other sources too. Pump shaping is the less demanding approach when a fixed, maximally entangled state is the goal, so the two approaches should be seen as complementary rather than competing.
	
	Figure~\ref{fig:Iqpms_setup}(b) illustrates the four-dimensional implementation. Successive QPMS stages transform photon pairs generated in the fundamental temporal mode, and path identity among the sources produces the coherent superposition of all generation events. The resulting state is
	
	\begin{equation}
	|\Phi_4\rangle
	=
	\frac{1}{2}
	\left(
	|A_0,A_0\rangle
	+
	|A_1,A_1\rangle
	+
	|A_2,A_2\rangle
	+
	|A_3,A_3\rangle
	\right),
	\end{equation}
	
	which is the temporal-mode analogue of path-identity entangled states already demonstrated in the orbital-angular-momentum degree of freedom \cite{Kysela2020}. The same construction extends directly to arbitrary dimensions and gives a modular approach for the programmable generation of high-dimensional temporal-mode entanglement.

	\section{High-Dimensional Entanglement Generation}
	
	To evaluate the performance of the proposed Quantum Pulse Mode Shifter (QPMS) architecture, we carried out numerical simulations of high-dimensional temporal-mode entanglement generation, based on the path-identity scheme described in the previous section. The simulations quantify the quality of the generated entangled states and how sensitive it is to the finite conversion efficiency of the QPGs.
	
	The simulated architecture is that of Fig.~\ref{fig:Iqpms_setup}, with each mode exchange realized by three QPGs as in Fig.~\ref{fig:qpms_design}. The model is set up as follows. Signal and idler photons are processed by identical QPMS chains. The photon pair generated by the source that is followed by $k$ QPMS stages ($k=0,\ldots,d-1$) is shifted from $|A_0\rangle$ to $|A_k\rangle$ by the $k$ successive exchanges $\hat Q_{0,1},\hat Q_{1,2},\ldots,\hat Q_{k-1,k}$. Each exchange consists of three QPGs with conversion efficiency $\eta=\sin^2\theta$ [Eq.~(\ref{eq:exchange_qpg}) with $\hat U_j\to\hat U_j(\theta)$], each with a fresh auxiliary channel, and any light left in the auxiliary channel is lost. Some of the amplitude therefore stays unconverted in the original mode, and some is lost. The sources are balanced, and all phases $\phi_j$ are set to zero. The two-photon amplitudes $\Psi_{ab}=\langle A_a,A_b|\Psi\rangle$ satisfy $\sum_{ab}|\Psi_{ab}|^2=R$, where $R$ is the heralding probability relative to the ideal case. The heralded state $\Psi_{ab}/\sqrt{R}$ is pure, and all measures given below refer to it. Propagation and coupling losses, spectral mismatch, and phase fluctuations are not included in the model.
	
	\subsection{Numerical Results}
	
	We characterized the generated states with the second-order Rényi entropy, the equivalent effective Schmidt number, and the entanglement-dimension witness proposed by Krenn \textit{et al.}~\cite{Krenn2014}.
	
	The second-order Rényi entropy,
	
	\begin{equation}
	S_2(\rho_A)
	=
	-\log_2
	\mathrm{Tr}(\rho_A^2),
	\end{equation}
	
	quantifies the mixedness of the reduced density matrix $\rho_A$ of the heralded state, and it reaches the maximum value $\log_2 d$ for a maximally entangled state in a $d$-dimensional Hilbert space. The corresponding effective Schmidt number,
	
	\begin{equation}
	K
	=
	\frac{1}{\mathrm{Tr}(\rho_A^2)},
	\end{equation}
	
	equals $K=2^{S_2}$ and gives the effective number of entangled temporal modes.
	
	To certify the dimensionality of the generated entanglement, we additionally evaluated the witness
	
	\begin{equation}
	W
	=
	\sum_{a=0}^{D-2}
	\sum_{b=a+1}^{D-1}
	\frac{
		V_x^{a,b}
		+
		V_y^{a,b}
		+
		V_z^{a,b}}
	{N^{a,b}},
	\end{equation}
	
	where $V_i^{a,b}=|\langle\sigma_i\otimes\sigma_i\rangle|$ ($i=x,y,z$) are the visibilities in the two-dimensional subspace spanned by the modes $a$ and $b$ of both photons, $\sigma_i$ are the Pauli matrices of that subspace, $N^{a,b}$ is the probability of finding both photons in this subspace, and $D=d$ is the number of modes considered. A maximally entangled state gives $W=3D(D-1)/2$, while a state with entanglement dimension at most $r$ satisfies $W\le 3D(D-1)/2-D(D-r)$. Exceeding this bound certifies entanglement of dimension at least $r+1$~\cite{Krenn2014}. The bound was derived for perfectly correlated modes, and this holds here up to the leakage caused by finite conversion efficiency.

	\begin{table}[htbp]
		\centering
		\caption{Simulated performance of the heralded biphoton state. $S_2$: second-order R\'enyi entropy (bits). $K=2^{S_2}$: effective Schmidt number. $W$: dimension witness (maximum $W_{\max}=3d(d-1)/2$). $R$: heralding probability relative to the ideal case. $\eta$: conversion efficiency of each QPG. The 87\% rows use the conversion efficiency reported for a single-stage QPG \cite{Brecht2014}; its mode selectivity of 80\% is not included here.}
		\begin{tabular}{lccccccc}
			\toprule
			Configuration & $d$ & QPG Efficiency & $S_2$ & $K$ & $W$ & $W_{\max}$ & $R$\\
			\midrule
			Ideal &4&100\%&2.000&4.00&18.0&18&1.000\\
			Optimistic&4&98\%&1.844&3.59&17.7&18&0.962\\
			Conservative&4&95\%&1.719&3.29&17.2&18&0.873\\
			Demonstrated&4&87\%&1.390&2.62&16.0&18&0.635\\
			\midrule
			Ideal &8&100\%&3.000&8.00&84.0&84&1.000\\
			Optimistic&8&98\%&2.799&6.96&82.2&84&0.899\\
			Conservative&8&95\%&2.545&5.84&78.2&84&0.725\\
			Demonstrated&8&87\%&1.732&3.32&65.8&84&0.426\\
			\bottomrule
		\end{tabular}
		\label{table:performance}
	\end{table}
	
	The simulation results are summarized in Table~\ref{table:performance}. For the four-dimensional system, the ideal configuration gives $S_2=2.000=\log_2 4$ and $W=18$, which are the values of a maximally entangled state. At a conversion efficiency of $95\%$ the entropy drops to $S_2=1.719$ (86\% of the maximum), which corresponds to an effective Schmidt number of $K=3.29$. The witness ($W=17.2$) still exceeds the threshold $W>14$ that certifies entanglement of the full dimension $d=4$, and the heralding probability is $R=0.87$.
	
\begin{figure}[htbp]
		\centering
		\includegraphics[width=\linewidth]{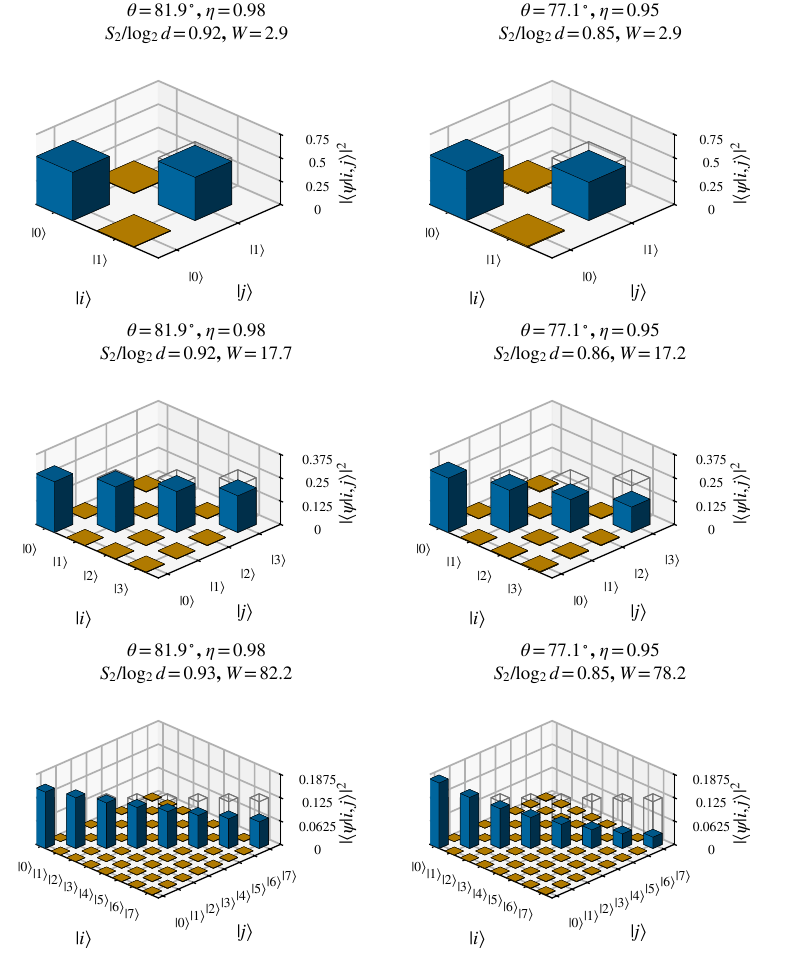}
		\caption{Joint temporal-mode probability $|\langle\psi|i,j\rangle|^2$ of the two-photon state for $d=2$, 4, and 8 (rows) and QPG conversion efficiency $\eta=\sin^2\theta=0.98$ and 0.95 (columns). The signal mode $|i\rangle\equiv|A_i\rangle$ is plotted along the $x$ axis and the idler mode $|j\rangle\equiv|A_j\rangle$ along the $y$ axis. Blue bars are the diagonal elements ($i=j$) and orange bars the off-diagonal elements ($i\neq j$). Gray outlines mark the ideal case $\eta=1$, where the diagonal elements are uniform and equal to $1/d$ (0.5, 0.25, and 0.125, the third $z$ tick). The probabilities are normalized to the ideal pair rate, so their sum equals the heralding probability $R$. For $\eta<1$ the element $|0,0\rangle$ can exceed $1/d$, since amplitude left unconverted in $|A_0\rangle$ adds coherently to it. The titles give $\theta$, $\eta$, the normalized second-order R\'enyi entropy $S_2/\log_2 d$, and the dimension witness $W$ (maximum $3d(d-1)/2$).}
		\label{fig:joint_prob}
	\end{figure}

	For the eight-dimensional system, a conversion efficiency of $98\%$ gives $S_2=2.80$ (93\% of $\log_2 8=3$) and $K=6.96$. At $95\%$ the effective Schmidt number stays above five ($K=5.84$), and $W=78.2$ exceeds the threshold $W>76$ for full-dimensional entanglement, although the heralding probability drops to $R=0.73$. Because the pair followed by $k$ QPMS stages undergoes $k$ exchanges, finite conversion efficiency unbalances the amplitudes $\Psi_{aa}$. This is what reduces $S_2$ below its maximum and lowers $R$ (Fig.~\ref{fig:joint_prob}).
	
	Figure~\ref{fig:joint_prob} shows the joint probability of finding the signal photon in mode $|i\rangle$ and the idler photon in mode $|j\rangle$, for $d=2,4,8$. At $\eta=1$ this probability is diagonal and uniform, while a finite efficiency progressively depletes the pairs with higher index.
	
\begin{figure}[htbp]
		\centering
		\includegraphics[width=\linewidth]{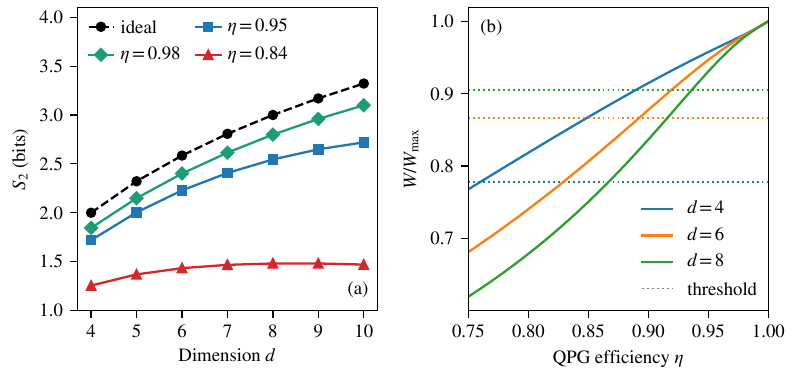}
		\caption{Simulated performance of the QPMS entanglement source versus the conversion efficiency $\eta=\sin^2\theta$ of each QPG (three QPGs per exchange). All quantities refer to the heralded biphoton state, and photon loss enters through the heralding probability $R$ (Table~\ref{table:performance}). (a) Second-order R\'enyi entropy $S_2=-\log_2\mathrm{Tr}\,\rho_A^2$ versus dimension $d$ for $\eta=0.98$, 0.95, and 0.84; the dashed line is the ideal case ($\eta=1$, $S_2=\log_2 d$). (b) Normalized dimension witness $W/W_{\max}$, with $W_{\max}=3d(d-1)/2$, versus $\eta$ for $d=4$, 6, and 8. Dotted lines mark the threshold $W/W_{\max}=1-2/[3(d-1)]$, above which entanglement of the full dimension $d$ is certified~\cite{Krenn2014}.}
		\label{fig:performance_results}
	\end{figure}

	Figure~\ref{fig:performance_results} summarizes how $S_2$ and $W$ depend on the QPG conversion efficiency. Imperfect mode conversion reduces both the R\'enyi entropy and the certified entanglement dimension. For $\eta\ge0.95$ the degradation is moderate and the full dimension is certified up to $d=8$. The efficiency needed to certify the full dimension increases with $d$, with thresholds of $\eta\gtrsim0.76$, $0.89$, $0.94$, and $0.96$ for $d=4$, 6, 8, and 10, respectively (the case $d=10$ is not shown in Fig.~\ref{fig:performance_results}). At $\eta=0.84$, on the other hand, $S_2$ saturates at about $1.5$ bits for $d\ge7$ and does not grow further with $d$, so scaling to larger dimensions needs QPG efficiencies well above this value.
	
	\section{Discussion}
	
	The numerical results indicate that the proposed QPMS-based architecture can generate high-dimensional temporal-mode entanglement with a large R\'enyi entropy, a high effective Schmidt number, and a witness that certifies the full dimension, as long as the QPG conversion efficiency is high enough ($\eta\gtrsim0.95$ for $d\le8$). The states are heralded by the detection of a photon pair, and a finite conversion efficiency lowers the heralding probability. The model accounts only for the finite conversion efficiency of the QPGs. Phase fluctuations, spectral mismatch, propagation and coupling losses, and timing jitter are all unavoidable in a practical implementation, and they still need to be analyzed. For orientation, the single-stage QPG reported in Ref.~\cite{Brecht2014} reached a conversion efficiency of 87\% at a mode selectivity of 80\% (as summarized in Ref.~\cite{Brecht2015}). At $\eta=0.87$ (Table~\ref{table:performance}), the present model gives $S_2/\log_2 d=0.70$ and $K=2.6$ for $d=4$, and the full dimension is still certified there. For $d=8$, however, this drops to $S_2/\log_2 d=0.58$ and $K=3.3$, and only entanglement of dimension six is certified. The efficiencies of $95\%$ and $98\%$ assumed above therefore call for QPGs beyond what has been demonstrated experimentally so far. Two-stage, Ramsey-type devices already reach a higher mode selectivity than single-stage ones \cite{Reddy2018}: for the same PPLN waveguide, the reported three-mode separability rose from 65--76\% (single-stage) to 70--83\%, depending on the pump-pulse shape, at a conversion efficiency of about 50\%. This is still well below the theoretical two-stage ceiling used next. A different, purely theoretical proposal replaces the traveling-wave geometry with an optical micro-cavity that has a large difference in finesse for the two frequency bands; numerical simulations of this design predict conversion efficiency and mode selectivity both above 98\% for a suitably shaped control pulse \cite{ReddyCavity2018}, but the scheme has not yet been built. The model also leaves out a second loss channel: the photon of the first source travels through all QPGs of the stages downstream of it, up to $3d(d-1)/2$ per photon arm, whether or not it is actually addressed. Using the propagation loss of 0.016~dB/cm and the device length of 90~mm quoted in Ref.~\cite{Brecht2015}, each QPG contributes about 0.14~dB, so this photon picks up roughly 2.6~dB for $d=4$ and 12~dB for $d=8$, before any coupling loss is added. Integrated cascades with low-loss interfaces are therefore needed for the larger dimensions. The imbalance of the diagonal elements can be partly compensated through the pump amplitudes of the individual sources. If they are chosen so that all diagonal elements become equal, by attenuating the stronger sources, $S_2/\log_2 d$ rises from 0.85 to 0.89 for $d=8$ at $\eta=0.95$, and from 0.58 to 0.69 at $\eta=0.87$. The heralding probability, however, drops from 0.73 to 0.48 and from 0.43 to 0.12 in these two cases. Balancing therefore trades rate for state quality. Finite mode selectivity is not included in the model either. Taking the theoretical two-stage selectivity ceiling of $S\approx98.46\%$ (gate fidelity $\approx95.4\%$) estimated in Ref.~\cite{Brecht2015}, a chain of $d(d-1)/2$ exchanges would have a fidelity of order $0.954^{d(d-1)/2}$, roughly 0.75 for $d=4$ and 0.27 for $d=8$; this is an optimistic bound that current two-stage devices have not yet reached.
	
	An important feature of the proposed architecture is its modularity. Because each QPMS stage is built from the same elementary QPG operation, higher-dimensional systems can be reached simply by adding more coherently pumped SPDC sources and extending the sequence of mode-shift operations. The number of sources ($d$) and of QPMS stages ($d-1$) grows linearly with the target dimension, but the total number of elementary exchanges per photon arm grows as $d(d-1)/2$, each of which needs three QPGs, and the efficiency required to certify the full dimension also increases with $d$ (Fig.~\ref{fig:performance_results}). The scheme therefore gives a systematic route toward programmable high-dimensional state generation, though its scalability is limited by the QPG efficiency and by the phase stability of a growing number of interferometric stages.
	
	Temporal-mode encoding also has practical advantages over spatially encoded implementations. All operations are performed within a single spatial channel, so the architecture is naturally compatible with optical fiber networks and is less sensitive to alignment errors, beam pointing, and environmental perturbations than spatial-path or orbital-angular-momentum platforms. This compatibility makes temporal modes attractive for long-distance quantum communication and for integrated photonic implementations. On the other hand, temporal-mode operations need shaped pump pulses to be synchronized with the photons at the level of the mode duration, which makes them sensitive to timing jitter \cite{Brecht2015}.
	
	Frequency-bin approaches based on electro-optic modulators and pulse shapers have already demonstrated programmable unitary operations and high-dimensional entanglement \cite{Kues2017,Lukens2017,Lu2018}. The QPMS instead works directly on broadband, field-orthogonal temporal modes, which are the natural basis of ultrafast pulsed sources and of QPG-based interfaces to quantum memories \cite{Brecht2015}, and its elementary operations are mode-selective frequency conversions rather than modulations. What this costs is a permutation-only functionality, a growing number of QPG stages, and the need for shaped pump pulses. Whether the temporal-mode approach offers an advantage over frequency-bin processing for a given task is something that still needs to be assessed.
	
	Table~\ref{table:comparison} summarizes the main characteristics of several high-dimensional photonic encoding platforms. The reported dimensions of spatial-mode and spatial-path encodings are larger than in the present simulation, but their compatibility with fiber networks is limited. Frequency-bin encoding already combines fiber compatibility with programmable operations. The QPMS adds temporal modes to this list, as a platform with high fiber compatibility and programmable cyclic shifts, whose dimension is so far supported only by simulation. The qualitative entries of Table~\ref{table:comparison} reflect our own assessment.
	
	\begin{table}[htbp]
		\centering
		\caption{Comparison of representative platforms for high-dimensional photonic entanglement.}
		\label{table:comparison}
		
		\resizebox{\linewidth}{!}{%
			\begin{tabular}{lcccc}
				\toprule
				\textbf{Platform} &
				\textbf{Reported Dimension} &
				\textbf{Fiber Compatibility} &
				\textbf{Stability} &
				\textbf{Programmability} \\
				\midrule
				Spatial (LG/OAM) modes \cite{Krenn2014,Babazadeh2017} & $\ge100$ & Low & Low & Limited\\
				Spatial paths, integrated \cite{Wang2018} & 15 & Moderate & Moderate & High\\
				Frequency bins \cite{Kues2017} & 10 & High & High & High\\
				\textbf{Temporal modes (this work)} & \textbf{10 (simulated)} & \textbf{High} & \textbf{Moderate} & \textbf{Cyclic shifts}\\
				\bottomrule
			\end{tabular}
		}
	\end{table}
	
	\section{Conclusion}
	
	We have proposed and theoretically studied a Quantum Pulse Mode Shifter (QPMS), a programmable device that implements deterministic cyclic transformations of photonic temporal modes through cascaded quantum pulse gates. By decomposing the generalized Pauli shift operator into a sequence of elementary mode-exchange operations, the proposed architecture gives a physically realizable way to manipulate high-dimensional temporal-mode states coherently.
	
	Building on this framework, we extended the path-identity principle to the temporal-mode domain and presented a scheme for generating high-dimensional entangled qudit states, where the dimension is set by the number of coherently pumped sources. Conventional temporal-mode processing relies mainly on mode-selective operations, whereas the QPMS enables deterministic unitary operations within the temporal-mode Hilbert space, which makes it a versatile tool for programmable quantum state engineering.
	
	Our numerical simulations show that, for QPG conversion efficiencies of $95\%$ or higher, the heralded states keep a large R\'enyi entropy ($S_2/\log_2 d\approx0.85$ for $d=4$ and $d=8$), effective Schmidt numbers of $K=3.3$ and $5.8$, and entanglement-dimension witnesses that certify the full dimension. The efficiency required for this certification grows with $d$, reaching about $0.94$ for $d=8$ and $0.96$ for $d=10$. The conversion efficiency of the QPGs is therefore the key figure of merit of the proposed architecture.
	
	The proposed QPMS gives a framework for deterministic temporal-mode quantum photonics and a route toward programmable high-dimensional quantum information processing. Because temporal modes are naturally compatible with optical fiber networks and integrated nonlinear photonic platforms, the proposed approach is well suited for applications in quantum communication, high-dimensional quantum networking, and photonic quantum information processing. Future work will focus on the experimental realization of the QPMS, on including phase noise, propagation losses, and spectral mismatch in the model, and on extending it to arbitrary unitary transformations in the temporal-mode Hilbert space.
	
	
	\bibliography{bib}

\end{document}